\documentclass[11pt,letterpaper]{article}
\usepackage[T1]{fontenc}
\usepackage{lmodern}
\usepackage[margin=1.10in]{geometry}
\usepackage{amsmath,amssymb,amsthm}
\usepackage{microtype,booktabs}
\usepackage{tikz}
\usetikzlibrary{arrows.meta,calc,positioning}
\PassOptionsToPackage{hyphens}{url}
\usepackage[hidelinks,pdfencoding=auto]{hyperref}
\hypersetup{pdftitle={Mandatory Pairs and Minimum Query Sets for Quantiles of Nearest-Neighbor Distances},
 pdfauthor={Jiaqian Qin},
 pdfsubject={Computational geometry and query complexity}}
\definecolor{ink}{HTML}{173247}
\definecolor{accent}{HTML}{006863}
\definecolor{rust}{HTML}{9D4129}
\newtheorem{lemma}{Lemma}
\newtheorem{theorem}[lemma]{Theorem}
\newtheorem{corollary}[lemma]{Corollary}
\newtheorem{proposition}[lemma]{Proposition}
\theoremstyle{remark}
\newtheorem*{remark}{Remark}
\newcommand{\OPT}{\mathrm{OPT}}
\newcommand{\NP}{\mathbf{NP}}
\newcommand{\PP}{\mathbf{P}}
\newcommand{\Q}{\mathbb{Q}}
\newcommand{\R}{\mathbb{R}}
\newcommand{\calD}{\mathcal D}
\newcommand{\Fseven}{F^{(7)}_\alpha}
\newcommand{\Gseven}{G^{(7)}_\alpha}
\newcommand{\sect}[1]{Section~\ref{#1}}
\newcommand{\lem}[1]{Lemma~\ref{#1}}
\newcommand{\thm}[1]{Theorem~\ref{#1}}

\title{\bfseries Mandatory Pairs and Minimum Query Sets\\[3pt]
  for Quantiles of Nearest-Neighbor Distances}
\author{Jiaqian Qin\\[3pt]
  \normalsize Sun Yat-sen University\\[1pt]
  \small\href{mailto:qinjq8@mail2.sysu.edu.cn}{\texttt{qinjq8@mail2.sysu.edu.cn}}}
\date{}

\begin{document}
\maketitle
\begin{abstract}
Each point of two indexed families has a finite list of candidate sites.
A query reveals one cross-distance. We seek a smallest batch determining
a quantile of the pooled nearest-neighbor distances or the larger of
the directional quantiles. A pair is mandatory if every sufficient
batch contains it. A rank obstruction excludes mandatory pairs in
affine general position with at least $d+2$ points per side. On the
line we give a polynomial-time test even with coincident sites.
For every fixed rational $0<\alpha\le1$, deciding necessity is
NP-complete in every fixed dimension at least two. Yet even on the
line with no mandatory pair, distinguishing a minimum batch size of
one from at least $1+\alpha N/2$ for $N$ points per side is NP-hard.
The same gap holds for optimal deterministic query depth. Both
reductions use distinct sites and binary uncertainty on one side,
and cover nearest ranks and Type~7 interpolation, including the
Hausdorff distance. In this binary model the two costs coincide and
are computable in polynomial time at $\alpha=0$. At the pooled median
a linear batch can coexist with logarithmic depth.
\end{abstract}

\section{Introduction}\label{sec:intro}

A range measurement gives a distance between two devices without
locating either in a common frame~\cite{dokmanic2015}. Suppose each
point in two families has a finite list of possible positions. We can
query the distance $D_{ij}$ between row point $i$ and column point $j$.
The distinction from querying a position matters even for fixed rows.
A column position would determine every entry in that column. A single
distance cannot distinguish two sites if the queried row lies on their
bisector. We seek the fewest distance queries that determine an exact
scalar, such as the Hausdorff distance, without requiring coordinate
recovery by multilateration.

A batch \emph{suffices} if its answers determine the scalar for every realization.
A pair is \emph{mandatory} if every sufficient batch contains it.
For direct queries to independent interval data, a coordinate is
mandatory exactly when varying it alone can change the value.
Any two inputs agreeing on these coordinates can be joined by changing
the others one at a time within the Cartesian product. Each change
preserves the value. Hence the mandatory coordinates form the unique
minimum sufficient batch.

Here the choices of positions are independent, but the entries are
coupled. Expanding $D_{ij}^2=\|x_i\|^2+\|y_j\|^2-2x_i^\top y_j$
gives two matrices of rank at most one and one of rank at most $d$.
Thus the matrix of squared distances has rank at most $d+2$.
Changing one entry alone may be impossible. How much does local
necessity tell us about the minimum batch size $\OPT$ or the optimal
worst-case deterministic adaptive cost $D^*$?

\paragraph{Two $40\times40$ examples.}
At the $95$th percentile consider two instances on the line, each with
40 fixed rows and 40 columns. In both, 28 columns have two possible
positions, distinguishable from any row. No single pair is mandatory.
In the first instance one measurement determines a nonconstant answer.
In the second there is a realization at which moving \emph{any one}
of the 28 uncertain points changes the answer. Even an adaptive
algorithm must examine all 28 columns on that realization. Thus
$\OPT=D^*=1$ in the first instance and $\OPT=D^*=28$ in the second
(\sect{sec:encoding}).

\paragraph{Results.}
We take the quantile of the pooled row and column minima or the
larger of the two directional quantiles. Both give the symmetric
Hausdorff distance at $\alpha=1$. Table~\ref{tab:results} covers
nearest ranks and Type~7 interpolation.

A witness to necessity must preserve all but one distance. A centered
rank constraint then forces a loss of affine dimension on one side
(\lem{lem:rank}). On the line this forces a coincidence if each side
has at least three points. In the plane arbitrarily many distinct
points can lie on one perpendicular bisector. A reflection isolates
a single distance whose necessity is NP-complete to decide.

For each fixed rational $\alpha\in(0,1]$, even on the line with no
mandatory pair, it is NP-hard to distinguish cost one from cost at
least $1+\alpha N/2$ for $N$ points per side. This holds for both
costs and rules out polynomial-time $o(N)$-factor batch approximation
on positive-optimum instances unless $\PP=\NP$. The gap survives
affine general position on each side. At $\alpha=0$ both costs are
easy to compute for fixed rows and binary columns. At the pooled
median they can differ exponentially.

\begin{table}[!htbp]
\centering\small
\caption{Results for both quantile conventions. Binary means fixed rows
and at most two sites per column. GP denotes affine general position
on each side, $+$ a fixed rational $0<\alpha\le1$. The gap is $1$
versus at least $1+\alpha N/2$. The last two rows use the pooled median
with $r=2^s$. Proposition~\ref{prop:decision} gives the decision bounds.}
\label{tab:results}
\setlength{\tabcolsep}{3pt}
\renewcommand{\arraystretch}{1.1}
\vspace{3pt}
\begin{tabular*}{.94\linewidth}{@{\extracolsep{\fill}}llcll@{}}
\toprule
Problem & Sites & $\alpha$ & Result & Reference\\
\midrule
Pair, $\OPT$, $D^*$ & Any $d$, binary & $0$ & $\PP$, $D^*=\OPT$ & Prop.~\ref{prop:zero}\\
\midrule
Mandatory pair & Line, distinct, $n,m\ge3$ & all & None & Cor.~\ref{cor:empty}\\
 & Line, arbitrary lists & input & $\PP$ & Thm.~\ref{thm:line}\\
 & $d\ge2$, GP, $n,m\ge d+2$ & all & None & Cor.~\ref{cor:empty}\\
 & $d\ge2$, distinct, binary & $+$ & NP-complete & Thm.~\ref{thm:plane}\\
\midrule
$\OPT$, $D^*$ & Line, distinct, binary & $+$ & NP-hard gap & Thm.~\ref{thm:budget}\\
 & $d\ge2$, GP, binary & $+$ & NP-hard gap & Prop.~\ref{prop:gp}\\
 & Line, one $r$-site column & $1/2$ & $(r+1,2)$ possible & Prop.~\ref{prop:adaptive}\\
 & Line, distinct, binary & $1/2$ & $(r+s,s+1)$ possible & Prop.~\ref{prop:adaptive}\\
\bottomrule
\end{tabular*}
\end{table}

\subsection{Related Work}

\paragraph{Explorable uncertainty.}
Kahan studied selection when individual values can be queried within
given bounds~\cite{kahan1991}. Erlebach and Hoffmann survey the
query-competitive framework~\cite{erlebach2015}. In geometric problems
an update can reveal a point position, as in work on maximal points and
convex hulls~\cite{bruce2005}. Hoffmann et al.~\cite{hoffmann2008}
consider both uncertain edge weights and uncertain vertex locations
for minimum spanning trees. Our queries reveal one cross-distance,
including when both endpoints are uncertain.

For matroids and other set systems, a nonadaptive query set may be
required to admit, after every possible answer, a solution optimal for
all remaining completions~\cite{durr2026,merino2019}. Such a solution
can have different values across those completions. Here the value itself
must be determined. Verification starts with a particular realization
and asks which answers certify a solution~\cite{diwan2026}. Mandatory
vertices have also been defined relative to a given
realization~\cite{bampis2021}. Our intersection is over batches
sufficient for all realizations.

\paragraph{Imprecise points and coverage.}
L\"offler and van Kreveld~\cite{loffler2010} study extremal convex
hulls of imprecise points. Knauer et al.~\cite{knauer2011} bound the
directed Hausdorff distance over realizations of planar disks.
Ranked nearest distances occur in partial Hausdorff
matching~\cite{huttenlocher1993}. We ask which observations determine
the realized statistic. At a fixed radius, choosing one of two column
sites on the line covers rows in one of two intervals, as in uncertain
segment cover~\cite{alipour2023}. Our reduction also controls reverse
distances and gives the same maximum on every failed covering.

\paragraph{Distance completion and rigidity.}
Euclidean distance matrices encode squared distances and support
reconstruction from partial data~\cite{dokmanic2015}. Low-rank
completion studies, among other questions, whether particular entries
are recoverable~\cite{kiraly2015}. For complete bipartite frameworks,
generic global rigidity concerns uniqueness of the configuration up to
congruence from its cross-distances~\cite{connelly2021}. We need only
one missing entry, and the configurations witnessing necessity can be
degenerate. The minor in \lem{lem:rank} applies to each realization
without a genericity assumption.

\section{Observations and Geometric Constraints}\label{sec:model}

\paragraph{Input and output.}
For each of $n$ rows and $m$ columns, $n,m\ge 1$, we are given explicit
nonempty finite lists $A_i,B_j\subset\Q^d$, respectively. A
\emph{realization} chooses $x_i\in A_i$ and $y_j\in B_j$ independently
for every index. We number rows and columns from zero. Sites may coincide
unless we require \emph{globally distinct sites}, meaning that all
positions in the union of the lists, counted with their list labels, are
pairwise distinct. Write
\[
 D_{ij}=\|x_i-y_j\|_2,\qquad
 a_i=\min_j D_{ij},\qquad b_j=\min_i D_{ij}.
\]
For a list $z$ of length $\ell$, write $z_{(k)}$ for its $k$th smallest
entry, counting multiplicities. Our two rank statistics are
\[
 F_R=(a\mathbin\Vert b)_{(R)},\qquad
 G_{r,s}=\max\{a_{(r)},b_{(s)}\},
\]
where $\Vert$ denotes concatenation, $1\le R\le n+m$, $1\le r\le n$,
and $1\le s\le m$. For the nearest-rank quantile $Q_\alpha(z)$ we use
$k=\max\{1,\lceil\alpha\ell\rceil\}$, so the zeroth quantile is the minimum.
The interpolated quantile of Type~7~\cite{hyndman1996} uses
$t=\alpha(\ell-1)$, $k=1+\lfloor t\rfloor$, and $\lambda=t-\lfloor t\rfloor$.
It is
\[
 Q^{(7)}_\alpha(z)=
 \begin{cases}
 z_{(k)} & \lambda=0,\\
 (1-\lambda)z_{(k)}+\lambda z_{(k+1)} & \lambda>0.
 \end{cases}
\]
In particular the interpolation is applied to distances before taking
the directional maximum. We write
\[
 F(\alpha)=Q_\alpha(a\mathbin\Vert b),\qquad
 G(\alpha)=\max\{Q_\alpha(a),Q_\alpha(b)\},
\]
and use $\Fseven,\Gseven$ for the corresponding expressions with
$Q^{(7)}_\alpha$. Here $\alpha\in[0,1]$ is rational. All rationals
are binary-encoded numerator--denominator pairs.

\paragraph{Information.}
A query to $(i,j)$ returns $D_{ij}$ exactly. A set $S$ of pairs is
\emph{sufficient} for a statistic $f$ if any two realizations agreeing on
all its answers have the same value of $f$. A batch is chosen before any
answer is seen. Let $\OPT$ be the minimum cardinality of a sufficient
batch and $D^*$ the minimum worst-case depth of a deterministic decision
tree computing $f$ exactly. Only queries are charged, so $D^*\le\OPT$.
We study the complexity of deciding necessity and optimizing the query
budget from the lists. We impose no time bound on decoding a sufficient
transcript.

For each pair of realizations with different outputs, consider the
entries on which they differ. A batch suffices exactly when it hits
every such difference set. The mandatory pairs correspond to singleton
difference sets.

\begin{lemma}[Witness for a mandatory pair]\label{lem:witness}
A pair $e$ is mandatory if and only if two realizations agree everywhere
outside $e$ and have different outputs.
\end{lemma}
\begin{proof}
Such realizations defeat every batch omitting $e$. Conversely, if $e$ is
mandatory, the batch of all other pairs fails to be sufficient.
\end{proof}

Relabel the tested pair as $(0,0)$. Call its endpoints \emph{marked} and
the other points \emph{unmarked}. The next condition holds separately in
each realization of a witness.

\begin{lemma}[Rank obstruction]\label{lem:rank}
If the unmarked rows and the unmarked columns each affinely span
$\R^d$ in one realization, then $n,m\ge d+2$ and the distances
outside $(0,0)$ uniquely determine $D_{00}$ among all realizations
in $\R^d$.
\end{lemma}
\begin{proof}
An affine spanning set needs at least $d+1$ points, all unmarked here.
Fix $i_*,j_*>0$ and form the matrix
\[
 C_{ij}=D_{ij}^2-D_{i j_*}^2-D_{i_* j}^2+D_{i_* j_*}^2
       =-2(x_i-x_{i_*})^\top(y_j-y_{j_*}).
\]
Its rank is at most $d$. From each unmarked side choose $d$ independent
difference vectors. They give an invertible $d\times d$ submatrix of
$C$, being the product of two nonsingular matrices up to a nonzero
factor. Border it with row and column zero. The determinant of the
resulting matrix is zero and is affine in $C_{00}$, with nonzero
coefficient equal up to sign to the known minor. This determines $C_{00}$,
hence $D_{00}^2$ and its nonnegative square root.
\end{proof}

We say the sites are in \emph{affine general position on each side}
if on either side no $d+1$ candidate sites lie in an affine hyperplane.
Sites are counted with their list labels. No condition is imposed on a
set mixing rows and columns.

\begin{corollary}[General position]\label{cor:empty}
For $d\ge1$ and $n,m\ge d+2$, affine general position on each side
implies that the mandatory set is empty for every statistic of the
distance matrix. In particular, globally distinct sites suffice on the
line when $n,m\ge3$.
\end{corollary}
\begin{proof}
After deleting the marked endpoints in any realization, choose $d+1$
remaining points on each side. Both choices affinely span $\R^d$.
Lemmas~\ref{lem:witness} and~\ref{lem:rank} exclude a witness for
every pair. On the line an affine hyperplane is a single point.
\end{proof}

\paragraph{The one-sided binary model.}
Here every row is fixed and each column is fixed or has two possible
positions. A query in a binary column is \emph{informative} if its two
possible answers differ. A binary column is \emph{essential} if some
assignment to all other columns makes flipping this column change $f$.

\begin{lemma}[Reading essential columns]\label{lem:bits}
In the one-sided binary model a batch is sufficient exactly when it
contains an informative query in each essential column. Consequently
$\OPT$ equals the number of essential columns and is at most $m$.
A pair is mandatory exactly when it is the only informative query in
an essential column. All other rows then lie on the perpendicular
bisector hyperplane of the two sites of that column.
\end{lemma}
\begin{proof}
The two realizations witnessing essentiality can be distinguished only
by an informative query in that column. At least one exists, since the
statistic depends only on distances. Conversely, two realizations with
the same answers to the stated queries agree on all essential bits.
Change their remaining differing bits one by one. Independence makes
each change feasible, and inessentiality preserves the output at each
step. The characterization of mandatory pairs follows by choosing one
informative query per essential column. A row gives equal distances to
two distinct sites exactly on their perpendicular bisector.
\end{proof}

\begin{lemma}[Exact comparisons]\label{lem:exact}
For all four quantile statistics, a proposed witness from
\lem{lem:witness} can be verified in polynomial bit complexity, including
when the rational quantile is part of the input.
\end{lemma}
\begin{proof}
Give each realization by its list indices. Squared distances are rational,
so equality outside the marked pair, nearest neighbors and order
statistics can be checked exactly. For Type~7 absorb each nonnegative
coefficient into its radicand by squaring the coefficient. Each value
before the directional maximum has the form $\sqrt a+\sqrt b$ with
$a,b$ nonnegative rationals. On squaring the two nonnegative values to
be compared, the difference has the form $c+\sqrt u-\sqrt v$. If $c<0$,
exchange the values and reverse the result. For $c\ge 0$, compare
$c+\sqrt u$ with $\sqrt v$ by squaring. The sign sought is that of
$z+2c\sqrt u$, where $z=c^2+u-v$. For $z\ge 0$ it is positive except
when $z=0$ and $cu=0$, which gives equality. For $z<0$ compare
$4c^2u$ with $z^2$. These tests also select the larger direction.
The number of squarings per comparison is constant and all rational
operands have polynomial bit length.
\end{proof}

\begin{proposition}[The minimum]\label{prop:zero}
In the one-sided binary model and in any dimension, at $\alpha=0$
one can find all mandatory pairs, an optimal batch, and both costs
$\OPT=D^*$ in polynomial time.
\end{proposition}
\begin{proof}
Both quantile conventions take the minimum, so
\[
 F(0)=G(0)=F^{(7)}_0=G^{(7)}_0=\min_{i,j}D_{ij}=\min_j b_j.
\]
The two possible values of $b_j$ depend only on column $j$. Write
them as $u_j\le w_j$, repeating the value of a fixed column. Put
$U=\min_j w_j$. A column is essential exactly when
\[
 u_j<U
 \quad\Longleftrightarrow\quad
 u_j<w_j\ \text{ and }\ u_j<\min_{k\ne j}w_k,
\]
with $\min\varnothing=+\infty$. Indeed, if $u_j\ge U$, either its
two values coincide or another column always attains at most $u_j$.
Conversely, choose all columns to attain their maxima. The output is
$U$, and switching any column with $u_j<U$ strictly decreases it.
Thus equality at the threshold never suffices for essentiality.

On this one realization a correct deterministic tree must make an
informative query in each essential column. Otherwise the corresponding
switch leaves every answer on the path unchanged. This matches the
batch bound of \lem{lem:bits}, which also gives the mandatory pairs.
One scan of the candidate cross-distances finds the extrema and
informative rows using only rational squared distances.
\end{proof}

\section{Deciding Necessity on the Line}\label{sec:line}

A side with at least one unmarked point \emph{collapses} if all its
unmarked points occupy the same site. We first show that the
two realizations in a witness can be processed using the same side.

\begin{lemma}[Eliminating opposite collapses]\label{lem:opposite}
On the line, suppose $n,m\ge 2$ and two realizations agree outside
$(0,0)$ but differ there. Either the unmarked rows collapse in both
realizations or the unmarked columns collapse in both.
\end{lemma}
\begin{proof}
By \lem{lem:rank} at least one side collapses in each realization.
Suppose there is no common side. Interchanging the realizations if
necessary, let the first have all unmarked rows at $p$ and the second
all unmarked columns at $q$. Denote the marked positions by $x,y$
and $x',y'$. For every $i,j>0$,
\[
 D_{ij}=|p-y_j|=|x'_i-q|=D'_{ij}.
\]
Fixing one $i$ makes $|p-y_j|$ constant over $j$. Fixing one $j$
then gives the same constant $z$ for $|x'_i-q|$ for all $i$.
These choices require only one unmarked index on each side.
The other shared distances satisfy
\[
 |x-y_j|=|x'-q|=:h,\qquad |x'_i-y'|=|p-y|=:\ell .
\]
Since there is no common collapse, the first realization has two
distinct unmarked column positions. Both $p$ and $x$ are equidistant
from these two positions, so both are their midpoint. Thus $x=p$
and $h=z$. In the second realization two distinct unmarked rows
likewise give $y'=q$ and $\ell=z$. Hence
$|x-y|=\ell=z=h=|x'-y'|$, a contradiction.
\end{proof}

Let $\calD$ be the sorted set of distances between all row and column
candidates. A \emph{cut} $t\in\calD$ records the counts
$R_t=\#\{i:a_i\le t\}$ and $C_t=\#\{j:b_j\le t\}$.
The dynamic program below processes the unmarked points on one side
in sequence. We use brackets for indicators and identify Boolean values
with zero and one.

\begin{lemma}[Simultaneous counts]\label{lem:counts}
For any constant number of prescribed cuts, one can enumerate in
polynomial time all attainable joint vectors of row and column counts
for pairs of realizations agreeing outside $(0,0)$ and differing there.
\end{lemma}
\begin{proof}
Enumerate $x,x'\in A_0$ and $y,y'\in B_0$ with
$\rho=|x-y|<|x'-y'|=\rho'$, ordering the realizations by the marked
distance. Swapping the two count vectors recovers the reverse order.
At a given cut put $w=[\rho\le t]$ in the first realization and
$w=[\rho'\le t]$ in the second.

\smallskip\noindent\emph{Both sides have unmarked points.}
By \lem{lem:opposite} it suffices to treat a common row collapse
and its transpose. Guess $p,p'\in\bigcap_{i>0} A_i$ and require
$|p-y|=|p'-y'|=\ell$. For each $j>0$ retain exactly the pairs
$z,z'\in B_j$ satisfying
\begin{equation}\label{eq:compat}
 |p-z|=|p'-z'|,\qquad |x-z|=|x'-z'|.
\end{equation}
At cut $t$ write $L=[\ell\le t]$, $u=[|p-z|\le t]$ and
$v=[|x-z|\le t]$. Start with $(A,B,c)=(L,0,0)$ and, for each
unmarked column, extend each reachable state by each retained pair via
\begin{equation}\label{eq:state}
 (A,B,c)\longmapsto (A\lor u,\ B\lor v,\ c+[u\lor v]).
\end{equation}
Here $A$ records whether the common unmarked row has a neighbor
within the cut, including the marked column. The bit $B$ records
whether the marked row has such an unmarked neighbor. The number
$c$ counts covered unmarked columns. Removing duplicate states
after each step preserves all three quantities. Terminal counts are
\begin{equation}\label{eq:counts}
 R_t=(n-1)A+[B\lor w],\qquad C_t=c+[L\lor w].
\end{equation}
Only $w$ may differ between the two realizations. The transpose
exchanges the lists, the marked endpoints and the two counts.

\smallskip\noindent\emph{One row.}
For $n=1<m$ let $V_j$ consist of the bits $[|x-z|\le t]$ for
$z,z'\in B_j$ with $|x-z|=|x'-z'|$. The recurrence and terminal
counts, for $1\le j<m$ and $c\in S_{m-1}$ at termination, are
\[
 S_0=\{0\},\quad S_j=\{c+v:c\in S_{j-1},\ v\in V_j\},\qquad
 (R_t,C_t)=([(c>0)\lor w],\,c+w).
\]

\noindent\emph{One column.}
For $m=1<n$ let $U_i$ consist of the bits $[|z-y|\le t]$ for
$z,z'\in A_i$ with $|z-y|=|z'-y'|$. For $1\le i<n$ use
\[
 S_0=\{0\},\quad S_i=\{c+u:c\in S_{i-1},\ u\in U_i\},\qquad
 (R_t,C_t)=(c+w,\,[(c>0)\lor w])
\]
with $c\in S_{n-1}$. If $n=m=1$ the initial state is terminal
and $R_t=C_t=w$.

\smallskip\noindent\emph{Joint reachability.}
For $k$ cuts keep a tuple of $k$ states. Each extension uses the
\emph{same pair of sites} at every cut, including in the one-row
and one-column recurrences. Discard a branch with no legal choice.
Inductively every reachable tuple has a realizing prefix of choices, obtained by extending a predecessor with the chosen pair. Conversely every legal
prefix follows a transition, since the equalities outside the marked
entry are exactly the tests imposed on the guesses and on each
pair. The unused lists are independent of the prefix.

\smallskip\noindent\emph{State count.}
Sort the cuts as $t_1<\cdots<t_k$. At each prefix, both $A$ and $B$
are nondecreasing across these cuts. Each is an OR of threshold
indicators for the same choices of sites. The set of covered unmarked
columns can only grow, so $0\le c(t_1)\le\cdots\le c(t_k)\le j$ after
$j$ columns. Each bit sequence has at most $k+1$ patterns. Taking
successive differences of the counts, including the gaps from zero
and to $j$, gives $k+1$ nonnegative integers summing to $j$.
Placing $k$ separators among $j+k$ slots counts these vectors. Thus
the number of states is at most
\begin{equation}\label{eq:states}
 (k+1)^2\binom{j+k}{k}\le (k+1)^2\binom{m-1+k}{k}.
\end{equation}
A column collapse exchanges $m$ with $n$. The one-sided boundary
recurrences need only the count vector. For fixed $k$, both the
state space and the number of explicit site pairs are polynomial.
\end{proof}

\begin{theorem}[Necessity on the line]\label{thm:line}
For arbitrary explicit candidate lists on the line, including coincident
sites, deciding whether a given pair is mandatory is in $\PP$ for
$F_R,G_{r,s}$ with any valid binary-encoded ranks. It is also in $\PP$
for both aggregations under either quantile convention with any
binary-encoded rational $\alpha\in[0,1]$. With $P$ the total list
length, the rank tests take $O(P^{10})$ arithmetic and state operations.
For Type~7 the bounds are $O(P^{19})$ for $\Fseven$ and $O(P^{25})$
for $\Gseven$.
\end{theorem}
\begin{proof}
Increasing the sole differing entry cannot decrease any of the
statistics. For ranks we have
\[
 F_R\le t\ \Longleftrightarrow\ R_t+C_t\ge R,\qquad
 G_{r,s}\le t\ \Longleftrightarrow\ R_t\ge r\ \text{and}\ C_t\ge s .
\]
Apply \lem{lem:counts} to each single cut $t\in\calD$ and accept if the
test holds only in the first realization. A strict difference is
detected at the smaller output, which belongs to $\calD$. In particular
it is insufficient in general to test only $\rho$. For the distance
vectors $(0,1)$ and $(2,1)$ realized by a single row at $1$ or $-1$
and columns at $1,0$, the maximum changes from 1 to 2 but the test
at zero fails in both cases.

Let $P$ be the sum of the list lengths. For a fixed set of $k\ge1$
cuts there are $O(P^6)$ guesses of marked and collapsed positions.
For each guess all site-pair tests together cost $O_k(P^2)$ operations,
since the sum of squared list lengths is at most $P^2$. For each
column retain only distinct sequences of the two contribution bits
$u,v$. There are at most $(k+1)^2$, by monotonicity, and the
one-sided recurrences need only one sequence.
By~\eqref{eq:states} a layer has $O_k(P^k)$ states. A direct-address
array indexed by the two switch positions and $k$ counts removes
duplicates in $O_k(P^k)$ time per layer, including initialization.
Over at most $P$ layers this costs $O_k(P^{k+1})$ per guess.
The sorted set $\calD$ has at most $P^2$ entries. Consequently
enumerating sets of up to $k$ cuts takes at most
\begin{equation}\label{eq:time}
 O_k\bigl(P^{2k}P^6(P^2+P^{k+1})\bigr)=O_k(P^{3k+7})
\end{equation}
arithmetic and state operations, including inspection of the terminal
tuples. Sorting distances and intersecting lists fit within this bound.
For a rank test $k=1$, giving $O(P^{10})$ operations. Nearest ranks
are computed by integer arithmetic.

For Type~7 use up to four cuts for the pooled statistic and up to
six for the directional maximum. For a specified
order statistic start with bounds $\min\calD$ and $\max\calD$.
A count at least its rank gives an upper bound $t$. A smaller count
gives the strict successor of $t$ in $\calD$ as a lower bound. Such
a successor exists whenever that count is attainable at a valid rank.
Use the tightest bounds from a joint state, adding counts for pooled
ranks. Interpolate the bounds with the same nonnegative coefficients.

For the directional maximum, accept when a lower bound on one
direction in the second realization exceeds both directional upper
bounds in the first. Joint reachability proves soundness. For
completeness, take a witness and choose a direction attaining the
larger output. Use the strict predecessors of its at most two
participating values as cuts, omitting a predecessor when the value
is already $\min\calD$. This makes its lower bound exact, even
with ties. In the smaller realization use the actual values of the
participating ranks in both directions, at most four further cuts.
Their upper bounds are exact. Thus some enumerated set detects the
witness. For the pooled statistic the same argument uses just two
lower and two upper cuts. Integral interpolation positions need only
one rank. Substituting $k=4,6$ into~\eqref{eq:time} gives the two
bounds. On the line the distances are rational. Sorting, counting
and interpolation use operands of polynomial bit length. The bounds
establish polynomial time without attempting to minimize the exponents.
\end{proof}

\section{Encoding Satisfiability by Nearest Distances}\label{sec:encoding}

We construct one family of instances for the two hardness results.
First we encode a formula in the maximum nearest distance. We then
arrange that the desired quantile is a strictly increasing function
of that maximum.

\paragraph{Occurrence bound.}
Start with a nonempty instance of 3SAT~\cite{karp1972}. Replace the
$t$ occurrences of a variable by distinct copies $z_1,\ldots,z_t$,
preserving their signs. For $t\ge 2$ add the clauses
$(\neg z_i\lor z_{i+1})$ in a directed cycle, with $z_{t+1}=z_1$.
If one copy is true then all are true, and either constant assignment
satisfies the cycle. Each copy occurs once in an original clause
and at most once with each sign in the cycle. Thus satisfiability
is preserved, every polarity occurs at most twice, and the clause
lengths are between one and three. Write $v,c$ for the numbers of
variables and clauses after this step. We can also start directly
with any formula satisfying these bounds.

\begin{figure}[!hb]
\centering
\begin{tikzpicture}[x=1cm,y=1cm,font=\small,
 cell/.style={align=center,inner sep=1pt,font=\small},
 ray/.style={draw=ink,line width=.6pt,-{Stealth[length=4.5pt]}},
 letter/.style={font=\scriptsize,inner sep=1pt}]
 \foreach \l/\r/\s/\t in {0/3.15/Polarity/{$2v$},3.27/5.58/Clause/{$c$},
   5.70/7.63/Control/{$1$},7.75/10.12/Balancing/{$1$},
   10.24/12.51/Marker/{$h$},12.63/14.9/Tail/{$N-K$}}{
   \path[fill=ink!5,draw=ink!48] (\l,0) rectangle (\r,.95);
   \node[cell,text=ink] at ({(\l+\r)/2},.48) {\s\\[-1pt]\t};
 }
 \draw[ray] (0,-.18)--(14.92,-.18);
 \node[letter,anchor=west,fill=white] at (.24,-.18) {increasing block origin};
 \node[anchor=west,text=ink] at (-.1,-.76) {One polarity block};
 \node[anchor=west,text=ink] at (11.15,-.76) {One clause block};
 \draw[ink!65] (0,-1.92)--(7.90,-1.92) (9.22,-1.92)--(14.90,-1.92);
 \foreach \x/\v in {.46/{-270},2.52/{-90},5.12/{90},7.2/{270},9.78/{0},14.38/{180}}{
  \fill[ink] (\x,-1.92) circle[radius=2.1pt];
  \node[letter,below] at (\x,-2.06) {$\v$};
 }
 \foreach \x/\v in {1.12/{-250},2.99/{-89},3.96/{1},6.63/{250},13.68/{160}}{
  \draw[fill=white,draw=accent,thick] (\x-.069,-1.989) rectangle (\x+.069,-1.851);
  \node[letter,above,text=accent] at (\x,-1.80) {$\v$};
 }
 \foreach \x/\v in {5.64/91,10.72/{2t}}{
  \draw[draw=rust,line width=.85pt,fill=white] (\x-.084,-2.004) rectangle (\x+.084,-1.836);
  \node[letter,below,text=rust] at (\x,-2.06) {$\v$};
 }
 \draw[rust,thick,densely dashed] (5.64,-1.81) to[out=48,in=132]
 node[pos=.5,fill=white,inner sep=2pt,font=\footnotesize]{one occurrence} (10.72,-1.81);
\end{tikzpicture}
\caption{Block order and multiplicities (top), with two blocks enlarged
below. Disks are rows and squares are candidate column sites. The
dashed arc joins the two alternatives of one column. Site labels give local offsets. Other arrivals at the clause are omitted.
Spacing is schematic.}\label{fig:line}
\end{figure}
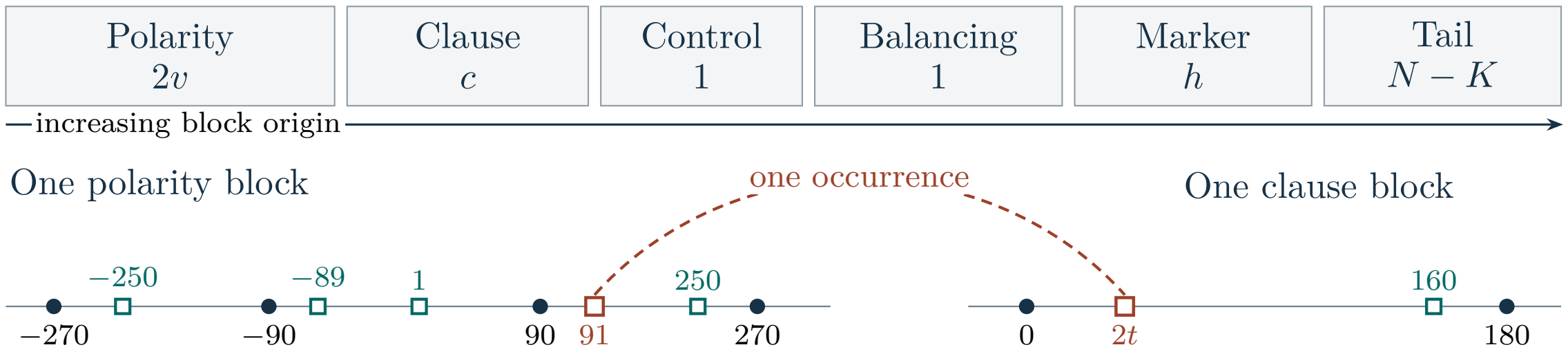

\paragraph{Order of the blocks.}
Place block origins at $0,2000,4000,\ldots$ on the line.
From left to right place the polarity blocks (positive immediately
followed by negative for each variable), the clause blocks, the control
block, the balancing block, the marker blocks, and the tail blocks
(Figure~\ref{fig:line}). All coordinates below are offsets from the
corresponding origin. Every offset lies in $[-270,400]$. Points
in different blocks are more than 400 apart.

\paragraph{Polarity and clause blocks.}
Each variable has one \emph{selector} column, with a site at offset
$1$ in each of its two blocks. Selecting the positive block means
true. Each polarity block has two slots, indexed by $\sigma\in\{-1,1\}$.
A slot contains a logical row at $x=90\sigma$, an auxiliary row at
$x+180\sigma$, and a fixed guard column at $x+160\sigma$.

Assign the occurrences of that polarity to distinct slots. The column
of a used slot may stay at $x+1$ or move to offset $2t$ in its clause
block, where $t\in\{1,2,3\}$ is its position in the clause. An unused
slot has a fixed column at $x+1$. Each clause has a logical row at
zero, an auxiliary row at 180 and a fixed guard column at 160.
Let $L$ be the maximum of all row and column nearest distances within
the polarity and clause blocks taken together.

\begin{lemma}[Exact value on failure]\label{lem:logic}
Every realization has $L\le 91$ or $L=160$. A realization with
$L\le 91$ exists exactly when the formula is satisfiable.
\end{lemma}
\begin{proof}
Every auxiliary row and its guard are 20 apart. Each selector is
within 91 of both logical rows in its chosen block. A slot column
is within 1 of its logical row when local, or within 6 of its clause
row when moved. This accounts for all columns and all auxiliary rows.

A used slot has a neighbor within 91 if its column stays or its
polarity is selected. Otherwise its own guard is at distance 160,
the other slot's local site is at distance at least 179, and no
other column is nearer than the guard. An unused slot always has a
local neighbor. A clause row has a neighbor within 6 if it receives
an occurrence, and otherwise its nearest distance is exactly 160.
This proves the dichotomy.

Given a satisfying assignment, set each selector accordingly and
send every true occurrence to its clause, leaving false occurrences
in their slots. All logical rows have neighbors within 91.
Conversely, if $L\le 91$, every moved occurrence must have its
polarity selected, and every clause must receive a moved occurrence.
The selectors therefore satisfy the formula.
\end{proof}

\paragraph{Control and balance.}
Give the control block one row at zero and a column at $80+100u$,
$u\in\{0,1\}$. The numbers of rows and columns so far are
\[
 R_0=8v+2c+1,\qquad C_0=9v+c+1,\qquad B=\max\{R_0,C_0\}+1.
\]
Indeed, the $4v+c$ logical rows each have an auxiliary row and a
guard. There are also $v$ selectors and $4v$ slot columns. In the
balancing block put rows at $i/(B+1)$ for $1\le i\le B-R_0$ and
fixed columns at $3+j/(B+1)$ for $1\le j\le B-C_0$.
Both lists are nonempty. Since $2R_0>C_0$ and $2C_0>R_0$,
\[
 \frac{i}{B+1}\le\frac{B-R_0}{B+1}<\frac12,\qquad
 \frac{j}{B+1}\le\frac{B-C_0}{B+1}<\frac12.
\]
All nearest distances here are less than 5. Each side now has $B$ points.

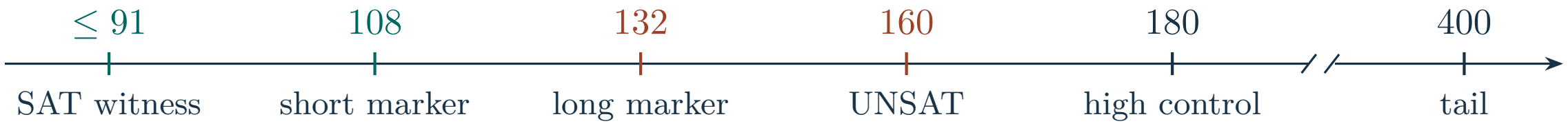
\begin{figure}[!htbp]
\centering
\begin{tikzpicture}[x=1cm,y=1cm,font=\small,
 leveltext/.style={font=\small\bfseries,inner sep=2pt,fill=white,
                   text height=1.6ex,text depth=.3ex},
 lab/.style={font=\footnotesize,inner sep=1pt,text=ink,
             text height=1.6ex,text depth=.4ex}]
 \draw[ink,semithick,-{Stealth[length=5pt]}] (0,0)--(14.95,0);
 \foreach \x/\val/\desc/\tone in
 {1.0/{\le 91}/{SAT witness}/accent,3.55/108/{short marker}/accent,
  6.1/132/{long marker}/rust,8.65/160/{UNSAT}/rust,
  11.2/180/{high control}/ink,14.0/400/{tail}/ink}{
   \draw[\tone,thick] (\x,-.11)--(\x,.11);
   \node[leveltext,above,text=\tone] at (\x,.16) {$\val$};
   \node[lab,below] at (\x,-.18) {\desc};
 }
 \draw[white,line width=3.3pt] (12.51,0)--(12.76,0);
 \draw[ink,semithick] (12.44,-.09)--(12.58,.09)
                       (12.66,-.09)--(12.8,.09);
\end{tikzpicture}
\caption{Distance levels in increasing order, with schematic spacing.
A satisfiable formula admits $L\le91$. An unsatisfiable one forces
$L=160$ in every realization. A failed choice for a satisfiable
formula also gives 160. The low control value is 80.}
\label{fig:ladder}
\end{figure}

\paragraph{Markers and tails.}
Fix a rational $\alpha=p/q\in(0,1]$ in lowest terms. Choose
\begin{equation}\label{eq:size}
 K=p\left\lceil\frac{2B}{p}\right\rceil,\qquad
 h=K-B,\qquad N=qK/p.
\end{equation}
In each of $h$ new marker blocks place a row at 120 and a binary
column at $12$ or $-12$. The possible distances are 108 (short) and
132 (long). The first $K$ points on each side constitute the
\emph{core}. Write $M$ for the maximum of the marker distances.
Finally, in each of $N-K$ tail blocks place a row at zero and a
fixed column at 400. Figure~\ref{fig:ladder} shows the resulting levels.

\begin{lemma}[Geometry and quantiles]\label{lem:quant}
All candidate sites in the construction are globally distinct.
Every query in a binary column is informative. If
$H=\max\{L,80+100u,M\}$, then in every realization
\begin{equation}\label{eq:transfer}
 F(\alpha)=G(\alpha)=H,\qquad
 \Fseven=\Gseven=\alpha H+(1-\alpha)400.
\end{equation}
For fixed $\alpha$ the construction has linear size in points and
polynomial bit complexity.
\end{lemma}
\begin{proof}
The row offsets in a polarity block are $\pm90,\pm270$ and the
possible column offsets are $1,-89,91,\pm250$. In a clause block
the rows are at $0,180$ and the possible columns at $2,4,6,160$.
The assignments of occurrences to slots and clause positions are
injective. The remaining blocks have distinct sites by construction,
and the blocks are disjoint.

An uninformative row would be the midpoint of the two column sites.
A selector midpoint lies in the empty gap between its adjacent
blocks, at offset 1001 from the first origin. An occurrence midpoint
is a half-integer, since its local site is odd and its clause site
even. It precedes the balancing block. In fact every row has integer
coordinate except for balancing rows, whose fractional parts
$i/(B+1)$ are strictly between zero and $1/2$.
The control midpoint is at local offset 130 and each marker midpoint
at zero, neither occupied by a row in its block. There are no other
switches.

Each point has a neighbor within its own block at distance at most
400. Hence the maximum nearest distance in the core is $H\le 180$,
and the tails contribute only entries equal to 400. Since $K=\alpha N$,
the nearest ranks are $K$ in each direction and $2K$ in the pooled
list. These select the respective core maxima, whose combined maximum
is $H$. For $\alpha<1$ the zero-based Type~7 positions are
$K-\alpha$ and $2K-\alpha$. Each interpolates the last core entry
with the first tail entry, assigning weight $\alpha$ to the former.
Taking a maximum commutes with this common increasing affine map.
For $\alpha=1$ there is no tail and the last entry alone is used.

Finally $2B\le K<2B+p$. For fixed $p,q$, the point count is linear
in the formula size and a common denominator $B+1$ gives integer
numerators of polynomial magnitude. If $q$ varies in binary, this
explicit padding need not be polynomial in its bit length.
\end{proof}

\paragraph{The example in \sect{sec:intro}.}
Use the formulas $x\land\neg x$ and $x\land x$, each with two unit
clauses. For $v=1$, $c=2$ and $\alpha=19/20$
we have $R_0=13$, $C_0=12$, $B=14$, $K=38$, $h=24$ and $N=40$.
The 28 binary columns are one selector, two occurrence columns,
one control and 24 independent markers. The other 12 columns are fixed. For $x\land\neg x$,
$L=160$ always, so $H$ is 160 or 180 according to the control bit.
For $x\land x$, select the positive polarity, send both occurrences
to their respective clauses, set $u=0$ and make every marker short.
Now $H=108$. Flipping just the selector uncovers both used slots. Returning just
one occurrence uncovers its clause. Each change gives 160. Flipping a marker gives 132 and flipping the control gives 180.
Thus each of the 28 bits is necessary at this one realization.
By \lem{lem:bits} any one reading per essential column suffices.
All distinctions persist under the Type~7 map $H\mapsto 19H/20+20$.

\section{Query Budgets on the Line}\label{sec:budgets}

\begin{theorem}[Linear gap]\label{thm:budget}
Fix a rational $\alpha\in(0,1]$ and any one of the four quantile
statistics. On the line with $N$ points per side, globally distinct
sites and one-sided binary uncertainty, it is NP-hard to distinguish
\[
 \OPT=D^*=1
 \qquad\text{from}\qquad
 \OPT\ge D^*\ge 1+\alpha N/2 .
\]
This holds with no mandatory pair and with every query in every binary
column informative. In this model deciding $\OPT>1$ is NP-complete.
Unless $\PP=\NP$, no polynomial-time algorithm returns a sufficient
batch within a factor $o(N)$ of optimum even when $\OPT\ge 1$.
\end{theorem}
\begin{proof}
Use the construction of \sect{sec:encoding}. Its size and informativeness
follow from \lem{lem:quant}. Every binary column has more than one
informative row, so \lem{lem:bits} gives an empty mandatory set.
By~\eqref{eq:transfer} we need only distinguish values of $H$.

If the formula is unsatisfiable, \lem{lem:logic} gives $L=160$ for
every realization. Consequently $H$ equals 160 when $u=0$ and 180
when $u=1$. One control query suffices and the empty transcript does
not determine the output.

If the formula is satisfiable, fix a realization $w_*$ with $L\le 91$,
low control and all markers short. Its value is $H=108$. Flipping one
marker gives 132 and flipping the control gives 180. Each of these $h+1$
variants differs from $w_*$ in a different single column.
Consider any correct deterministic decision tree and answer according
to $w_*$. If it stops without reading one of these columns, take the
variant flipping just that column. Inductively, identical answer
prefixes force identical next queries or the same decision to stop.
Every query on this path avoids the flipped column and receives the
same answer. The two realizations reach the same leaf with different
correct outputs, a contradiction. Hence
\[
 \OPT\ge D^*\ge h+1=K-B+1\ge 1+K/2=1+\alpha N/2 .
\]
This path argument also justifies the adaptive cost in
\sect{sec:intro}. Satisfiability is equivalent to $\OPT>1$.
By \lem{lem:bits}, two distinct essential columns certify this
inequality. Give a separate pair of realizations witnessing each
flip and check them by \lem{lem:exact}.

A polynomial-time $o(N)$-approximation by a sufficient batch would
cost less than $1+\alpha N/2$ on unsatisfiable instances for large $N$.
Feasibility excludes that cost in the satisfiable case. Bounded $N$
bounds the number of literal occurrences, so enumeration handles
the remaining cases. This would put 3SAT in $\PP$.
\end{proof}

\begin{remark}[Tightness and amplification]
Querying one informative entry in every column admitting one takes
polynomial time and suffices by \lem{lem:bits}. Thus $\OPT\le N$,
and the $N$-factor guarantee for $\OPT\ge1$ is tight in order
if $\PP\ne\NP$.

For fixed rational $0<\epsilon<1$, use
$K=p\lceil B/(\epsilon p)\rceil$ in~\eqref{eq:size}, retaining
$h=K-B$ and $N=qK/p$. Then $B\le\epsilon K$ gives
$\OPT\ge D^*\ge1+(1-\epsilon)\alpha N$ in the large case, still
with linearly many points. For a fixed real $\epsilon$ use a smaller
positive rational. At $\alpha=1$ the coefficient can approach one.
\end{remark}

\paragraph{Adaptivity.}
In the binary model $\OPT\le 2^{D^*}-1$. The union of an optimal
tree's internal queries simulates it, and level $i$ has at most
$2^i$ nodes starting at level zero. Logarithmic depth can suffice
even for linear batch size.

\begin{proposition}[Adaptivity at the pooled median]\label{prop:adaptive}
For $r=2^s$, $s\ge1$, line instances with fixed rows, distinct sites
and $n+m=4r-2$ attain $(\OPT,D^*)=(r+1,2)$ with one $r$-site column
and $(r+s,s+1)$ with only binary columns, under either convention.
\end{proposition}
\begin{proof}
Put $L=4r$ and use local coordinates in blocks spaced $10L$ apart.
Data block $i$, $0\le i<r$, has row 0 and column $L+(2i+b_i)/(8r)$
for $b_i\in\{0,1\}$. A selector of size $t$ has rows $1,\ldots,2t-1$
and column $2j-\tfrac12-L$. Use one selector with $t=r-1$ and
$j\in\{0,\ldots,t\}$, or one per $t=2^a$, $0\le a<s$, with $j\in\{0,t\}$.

All sites are distinct and within $2L$ of their origins, so nearest
neighbors are local. Selector row $a$ has distance $L+a-2j+\tfrac12$.
Thus $2j$ values lie below $L$ (for $j>0$, the first $2j-1$ rows
and the column minimum). The other selector values exceed $L+\tfrac14$. Data values lie in $[L,L+\tfrac14)$,
in increasing block order, each twice. Since $\sum t=r-1$, both
central ranks $2r-1,2r$ read block $r-1-\sum j$.

Every block index occurs, by binary expansion in the second case.
Changing any selector changes the index, and each data bit matters
when indexed. A batch must therefore query every column. Each column's sites lie to one side of its first
local row, so that row identifies the site. A tree can read just the
selectors and the indexed column. In the first case one query has
at most $r$ outcomes. In the second, a depth-$s$ binary tree has at
most $2^s$ leaves. Neither suffices, since all $2r$ outputs occur.
\end{proof}

\clearpage
\section{Mandatory Pairs in the Plane}\label{sec:plane}

Corollary~\ref{cor:empty} excludes a mandatory pair in affine general
position once each side has at least $d+2$ points. In the one-sided
binary model, \lem{lem:bits} identifies the precise degeneracy needed.
All unmarked rows must lie on one perpendicular bisector. The plane
allows arbitrarily many distinct rows there, whereas the line allows
only one distinct position.

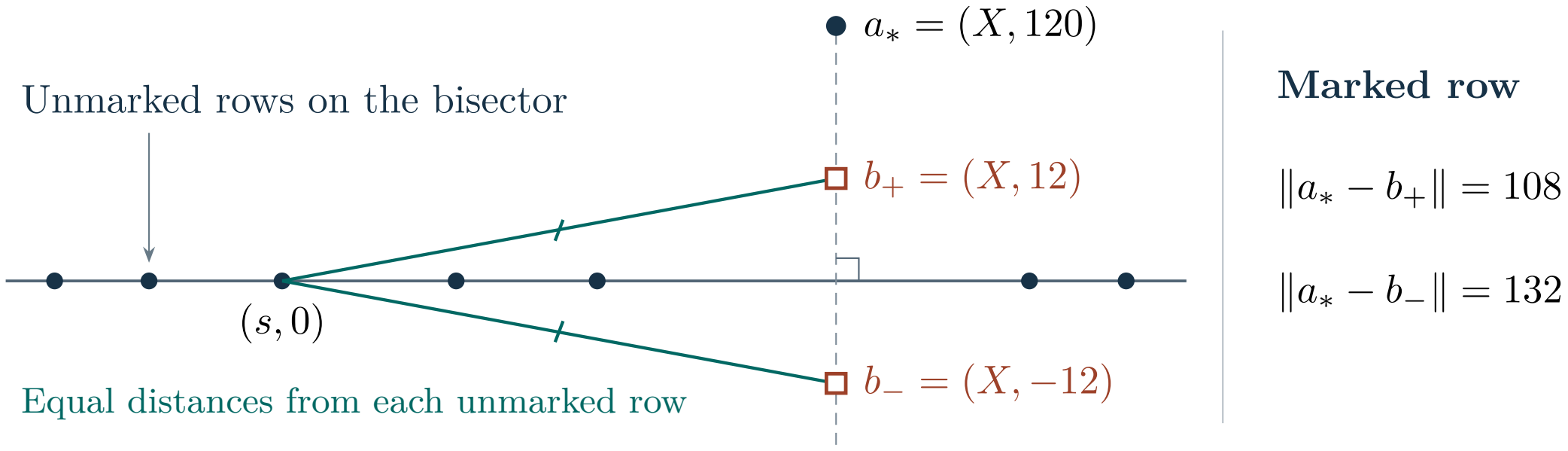
\begin{figure}[!htbp]
\centering
\begin{tikzpicture}[x=1cm,y=1cm,font=\small,
  link/.style={line width=.8pt,draw=accent},
  tag/.style={inner sep=2pt,fill=white,font=\small}]
 \draw[ink!75,line width=.7pt] (0,0)--(10.38,0);
 \draw[ink!55,densely dashed] (7.3,-1.44)--(7.3,2.27);
 \draw[ink!75] (7.3,.20)--(7.50,.20)--(7.50,0);
 \foreach \x in {.43,1.26,2.43,3.96,5.20,9.0,9.85}
   \fill[ink] (\x,0) circle[radius=2.1pt];
 \node[tag,below] at (2.43,-.12) {$(s,0)$};
 \draw[link] (2.43,0)--(7.3,.90);
 \draw[link] (2.43,0)--(7.3,-.90);
 \foreach \sign in {-1,1}
   \draw[link] (4.83,{\sign*.445-.092})--(4.90,{\sign*.445+.092});
 \node[anchor=west,text=ink] at (0,1.60) {Unmarked rows on the bisector};
 \draw[ink!65,-{Stealth[length=4pt]}] (1.26,1.30)--(1.26,.16);
 \fill[ink] (7.3,2.24) circle[radius=2.5pt];
 \node[right=3pt] at (7.3,2.24) {$a_*=(X,120)$};
 \foreach \y/\sym/\v in {.90/+/12,-.90/-/{-12}}{
   \draw[draw=rust,fill=white,line width=.9pt] (7.215,\y-.085) rectangle (7.385,\y+.085);
   \node[right=3pt,text=rust] at (7.3,\y) {$b_{\sym}=(X,\v)$};
 }
 \draw[ink!30] (10.7,-1.25)--(10.7,2.20);
 \node[anchor=west,text=ink,font=\small\bfseries] at (11.04,1.73) {Marked row};
 \node[anchor=west] at (11.04,.81) {$\|a_*-b_+\|=108$};
 \node[anchor=west] at (11.04,-.10) {$\|a_*-b_-\|=132$};
 \node[anchor=west,text=accent,font=\footnotesize] at (0,-1.08)
 {Equal distances from each unmarked row};
\end{tikzpicture}
\caption{Reflection of the first marker column across the horizontal
axis. The marked row lies off the bisector. The two sites are alternatives
for the same column, and only one distance distinguishes them. Vertical
spacing is schematic.}\label{fig:plane}
\end{figure}

\begin{theorem}[Necessity in higher dimensions]\label{thm:plane}
For every fixed $d\ge 2$, every fixed rational $\alpha\in(0,1]$ and
each of the four quantile statistics, deciding whether a designated
pair is mandatory is NP-complete. This holds for globally distinct
sites with one-sided binary uncertainty and equal numbers of points
on the two sides.
\end{theorem}
\begin{proof}
Membership follows from Lemmas~\ref{lem:witness} and~\ref{lem:exact}.
Embed the construction of \sect{sec:encoding} on the horizontal axis.
At the origin $X$ of the first marker block replace its row by
$a_*=(X,120)$ and its two column sites by
$b_+=(X,12)$ and $b_-=(X,-12)$. Test the entry between that row and
column. Distances to other blocks still exceed 400 by horizontal
separation. The two local readings remain 108 and 132, so all nearest
distances and~\eqref{eq:transfer} are preserved. Sites remain distinct.
For each unmarked row $(s,0)$ the squared distance to either site is
$(s-X)^2+12^2$. Only the tested reading changes under reflection
(Figure~\ref{fig:plane}).

For a satisfiable formula take a realization with $L\le 91$, low
control and all markers short. Reflecting the designated column
changes $H$ from 108 to 132 and gives a witness by \lem{lem:witness}.
For an unsatisfiable formula the output depends only on the control.
The control row paired with its own column determines that bit and
is available outside the tested entry. Thus even simultaneous changes
to other column choices cannot give a witness. This proves hardness
in the plane. Appending zero coordinates proves it in every higher
fixed dimension.
\end{proof}

\begin{corollary}[Bounded displacement]\label{cor:bound}
Theorem~\ref{thm:plane} still holds if the two sites of every binary
column are at distance at most $2\delta$ for any prescribed rational
$0<\delta\le 12$. The tested distances can be $132-2\delta$ and $132$.
\end{corollary}
\begin{proof}
Return to the first $B$ points per side in the line construction,
fixing the control at 80. Over all their candidate coordinates $u$,
choose the smallest integer $D\ge 2$ with
$D>2(1+\max|u|)\max\{1,1/\delta\}$. Send each row coordinate $u$
to $(u/D,0)$ and each column coordinate $u$ to $(u/D,H_0)$, where
$H_0=132-50/D^2$. Horizontal coordinates have absolute value less
than 1 and total span less than $2\delta$. A cross-distance $s$
within this part is transformed by the strictly increasing function
$\phi(s)=\sqrt{H_0^2+s^2/D^2}$. In particular,
\[
 \phi(s)^2-132^2=\frac{s^2-13200+2500/D^2}{D^2},
 \qquad \phi(91)<132<\phi(160).
\]
The order of all distances in this part is preserved.

At $X=2000$ place a row at $(X,132-\delta)$ and the designated column
at $(X,\delta)$ or $(X,-\delta)$. Use the next $h-1$ block origins
for fixed pairs at distance 80 and then the $N-K$ tail origins for
fixed pairs at distance 400, all on the axis with spacing 2000
between origins. All sites are distinct. All unmarked rows lie on
the axis, so the two alternatives agree outside the tested entry.
The compressed part has nearest distances below 400, and the blocks
are separated from it and each other by more than 400.

If the formula is unsatisfiable, the maximum nearest distance in the
compressed part is always $\phi(160)>132$ by \lem{lem:logic}.
The core maximum is therefore constant. If it is satisfiable, choose a
realization with compressed maximum at most $\phi(91)<132$.
The short alternative then gives a core maximum strictly below 132,
and the long one gives exactly 132. The short reading itself need
not equal the core maximum. The tail argument of \lem{lem:quant}
preserves this strict distinction. The integer $D$ and the resulting
rational coordinates have polynomial bit length, even for binary
rational $\delta$. Higher dimensions again follow by embedding.
\end{proof}

Compression can shrink the separation between output values, so
the corollary concerns exact readings.

\paragraph{Global budgets without the bisector.}
The preceding reflection needs a hyperplane containing all unmarked rows.
The reduction for query budgets can avoid every such degeneracy.

\begin{proposition}[Budgets in general position]\label{prop:gp}
For every fixed $d\ge2$ the gap and batch inapproximability of
\thm{thm:budget} hold in affine general position on each side, even
with globally distinct sites and no mandatory pair.
\end{proposition}
\begin{proof}
Embed the line construction on the first axis. Translate each logical
row and its own guard together. Translate every other candidate site
separately. We will use vectors of norm less than
$\eta=1/(16(B+1))$. All initial sites are distinct multiples of
$1/(B+1)$ along the axis. Distances change by less than $2\eta$,
so distinct sites stay distinct. Unequal readings differ initially by at least
$1/(B+1)>4\eta$ and therefore stay unequal.
In particular every row still reads every binary column.

Process the groups in any order. For each proposed site $z'$ and
each set $S$ of one to $d$ earlier sites on its side, test affine
independence of $S\cup\{z'\}$ by checking that the vectors $x-z'$,
$x\in S$, have rank $|S|$ over $\Q$. By induction $S$ is affinely
independent. A failed test puts $z'$ in the affine hull of $S$, hence
in a fixed hyperplane containing that hull. Along the translated curve
\[
 z'=z+\frac{\eta}{2d}(\tau,\tau^2,\ldots,\tau^d),\qquad 0<\tau<1,
\]
for the original site $z$, the hyperplane equation gives a nonzero
polynomial of degree at most $d$, excluding at most $d$ values of $\tau$.
Each group contains at most one site per side. With $P$ candidate
sites in total, try $\tau=i/(T+1)$ for $1\le i\le T$, where
$T=1+2d\sum_{j=1}^d\binom Pj$. A common choice exists, with
displacement norm at most $\sqrt d\,\eta/(2d)<\eta$.
For fixed $d$ the tests take polynomial time and use rationals of
polynomial bit length. This maintains affine independence of every
set of at most $d+1$ sites on either side.

An uncovered logical row still has its guard at exactly 160. All
other columns were strictly farther away, and all covered rows,
auxiliary rows and logical columns retain distances below 92.
Hence every failed cover still gives $L=160$. Each marker or control
reading changes by less than one, preserving the strict gaps between
these levels. Each tail pair remains isolated and fixed, so the first
tail value, if present, is the same constant in both directions.
The proof of~\eqref{eq:transfer} therefore applies with this constant
in place of 400. On an unsatisfiable instance only the control matters.
On a satisfying cover with low control and all markers short, changing
any marker or the control strictly increases the output. The same
path argument and the unchanged sizes give the claimed gap. No pair
is mandatory by \lem{lem:bits}. For $N\ge d+2$ this also follows
from Corollary~\ref{cor:empty}.
\end{proof}

\section{Discussion and Open Problems}\label{sec:discussion}

\begin{proposition}[Query budgets]\label{prop:decision}
For each of the four statistics and each fixed rational $\alpha\in(0,1]$,
deciding $\OPT\le k$ is coNP-complete in the one-sided binary model
on the line. For arbitrary lists, deciding $\OPT\le k$ is in
$\Sigma_2^p$ and deciding $D^*\le k$ is in $\mathrm{PSPACE}$.
\end{proposition}
\begin{proof}
By \lem{lem:bits}, $\OPT>k$ in the binary model exactly when at
least $k+1$ columns are essential. A separate single-flip witness
for each of $k+1$ distinct columns suffices by \lem{lem:exact}.
For $k=1$ the complement is NP-complete by \thm{thm:budget}.

For arbitrary lists, guess a mask of at most $k$ of the $nm$ pairs.
For every two realizations agreeing on the mask, require equal outputs.
The mask and list indices have polynomial length, and \lem{lem:exact}
gives a polynomial-time predicate.

For $D^*$ cap $k$ at $nm$. Stop if all completions of the transcript
give the same output. Otherwise a remaining budget $b$ suffices
exactly when $b>0$ and some query leaves a sufficient budget $b-1$
for every feasible answer. Enumerate list choices to test
feasibility and constancy by \lem{lem:exact}. Depth-first search
stores polynomially many bits at each of at most $nm$ query levels.
\end{proof}

\paragraph{General position.}
Independent perturbations can split the common failure value
$L=160$ in \lem{lem:logic}. Proposition~\ref{prop:gp} preserves
that tie by moving each guard with its row. Both budgets remain
hard to compute in affine general position. On positive-cost inputs the amplified gap
also excludes polynomial-time upper estimates of $D^*$ within
$cN$ for fixed $0<c<\alpha$, unless $\PP=\NP$. Indeed, choose
$\epsilon$ with $c<(1-\epsilon)\alpha$. An estimate between $D^*$
and $cND^*$ would separate the two cases for all sufficiently large
$N$. For $\alpha<1$, what leading constant is attainable for either
cost? What if all candidate cross-distances must also be distinct?

\paragraph{Fewer cuts on the line.}
The decision procedure for Type~7 enumerates certificates for several
order statistics simultaneously. Can one exploit the fact that only
one row minimum and one column minimum can change to avoid enumerating
all choices of cuts? A faster algorithm must still couple the site
choices used to test different ranks.

\paragraph{Decision bounds.}
Is the $\Sigma_2^p$ bound for $\OPT\le k$ tight under two-sided
uncertainty? What if the rows are fixed and the column lists have
arbitrary size? Is the space bound for $D^*\le k$ tight?

\paragraph{Input quantiles.}
Allowing $\alpha=p/q$ as binary input already includes each fixed
positive rational as a special case. In particular the planar decision
problem remains NP-complete by \thm{thm:plane} and \lem{lem:exact}.
The padding in~\eqref{eq:size} can require at least $q$ points per
side. The remaining issue is the dependence on the ranks when
$\alpha$ is constrained to decrease with the input size. For
$0\le\alpha\le1/(n+m)$ all nearest ranks are one. Beyond this range,
what bounds hold for prescribed sublinear ranks, or for Type~7 when
the second order statistic has a small positive weight?

\paragraph{Use of Generative AI.}
During the preparation and revision of this manuscript, the author used
OpenAI Codex to assist with developing and checking selected
constructions and proofs, implementing the verification scripts, and
editorial revision.

\appendix
\section{Computational Sanity Checks}\label{sec:checks}

For small line instances we grouped realizations by all readings
outside the tested pair and compared output variation within each
group with the count algorithm. The checks included 5,126 inputs,
39,593 rank tests and 1,162 interpolation tests. We also checked
comparisons of sums of radicals against exact rational cases.

Truth-table checks covered 368 constructions across 14 rational
quantiles. With fewer markers, exhaustive decision-tree calculations
covered 48 auxiliary instances with 6,336 realizations. Separate
bounded-displacement tests covered 50,560 realizations of 80 instances
in dimensions two and three. We also compared the zero-quantile criterion with exact
minimax trees, enumerated monotone states for up to six cuts, and
checked both median constructions for $r=2,4,8$. We tested the
paired translations in dimensions two and three. These finite
checks search for counterexamples independently of the proofs.

The verification scripts accompany this manuscript as ancillary files.
\bibliographystyle{plainurl}
\begingroup
\raggedright
\interlinepenalty=10000
\bibliography{references}
\endgroup
\end{document}